\documentclass[a4paper,11pt]{article}
\usepackage{pos}
\usepackage{amsmath}
\usepackage{booktabs}

\newcommand{\xm}{X_{\max}}
\newcommand{\dx}{\Delta X_{\max}}
\newcommand{\unit}{\mathrm{g\,cm^{-2}}}
\newcommand{\rh}{R_{\mathrm{had}}}

\title{Measurements of Ultra-high-energy Cosmic-ray Mass Composition Burdened by Systematic Uncertainties Coming from Air-shower Modelling}
\ShortTitle{UHECR Mass Composition and Air-shower Modelling Systematics}

\author*[a]{Jakub Vícha}

\affiliation[a]{FZU - Institute of Physics of the Czech Academy of Sciences,\\
  Na Slovance, 1999/2, Praha, Czech Republic}

\emailAdd{vicha@fzu.cz}

\abstract{
The interpretation of ultra-high-energy cosmic-ray measurements in terms of primary mass composition is limited by uncertainties in the modelling of hadronic interactions in extensive air showers coming from extrapolations well beyond the kinematic and energy regimes accessible at the Large Hadron Collider. These extrapolations introduce substantial systematic uncertainties in the predicted depth of shower maximum ($\xm$) and the muonic signal at the ground. 
Recent analyses of the Pierre Auger Observatory data indicate that modifications of the predicted depth of shower maximum and of the hadronic ground signal improve the simultaneous description of both observables. The latest hadronic interaction models reduce some discrepancies but do not eliminate the deficit in the simulated hadronic signal. The model extrapolations of the proton--proton inelastic cross-section remain compatible with measured data, while the true $\xm$ scale remains the main source of systematic uncertainty of the primary mass composition.

The small fluctuations of the measured $\xm$ using Deep Neural Network above 40 EeV can constrain the predicted absolute scale of $\xm$. Assuming pure nitrogen and iron nuclei as limiting mass compositions at the highest energies, the preliminary quasi model-independent constraints on the evolution of the primary fractions and implications for the muon deficit are discussed. 

}

\FullConference{
  23rd International Symposium on Very High Energy Cosmic Ray Interactions (ISVHECRI 2026)\\
  6--10 July 2026\\
  Lecce, Italy
}

\begin{document}
\maketitle

\section{Introduction}
The mass composition of ultra-high-energy cosmic rays (UHECRs) is a key ingredient in the interpretation of their energy spectrum and arrival directions. It is not measured directly at the highest energies, but inferred from the properties of extensive air showers. The hadronic interactions driving these cascades are extrapolated beyond the center-of-mass energies and into kinematic regions poorly covered by collider measurements. In particular, a substantial fraction of the energy flow occurs in the very forward region. Consequently, differences between interaction models propagate into systematic uncertainties on the inferred primary masses.

The atmospheric depth of the shower maximum, $\xm$, and the number of muons reaching the ground, $N_\mu$, are particularly relevant. 
Heavier primaries tend to develop earlier and produce more muons. Changes in cross section, elasticity and multiplicity can also modify both observables, making a single-observable interpretation ambiguous. The air-shower simulations demonstrate that the two observables respond differently to changes in the hadronic interaction properties \cite{ulrichAndmochi}.

The hybrid design of the Pierre Auger Observatory \cite{PACosmicObservatory} is particularly advantageous in this respect. The Fluorescence Detector (FD) measures the longitudinal development of the shower, including $\xm$ and the calorimetric energy, while the Surface Detector (SD) samples the particles at ground level. The signal of water-Cherenkov station at 1000 m from the shower axis, $S(1000)$, and the time structure of the signals provide information complementary to the longitudinal profile. The following discussion focuses on how these measurements can constrain the absolute scale of the simulated $\xm$ distributions and reduce the associated mass composition uncertainty.

\section{Cross sections and mass composition from longitudinal profiles}
The full distribution of $\xm$ is sensitive to the relative abundances of different nuclei. Fits based on simulated templates \cite{fractions} exploit not only its mean but also its shape. However, the inferred fractions depend strongly on the absolute $\xm$ scale predicted by the interaction model. An alternative use of the distribution is to select its deepest tail, which is assumed to be enriched in proton showers, and fit an exponential,
 $\frac{\mathrm{d}N}{\mathrm{d}\xm}\propto\exp(-\xm/\Lambda_\eta)$.
The attenuation length $\Lambda_\eta$ is related to the proton--air interaction cross section through simulations. The relation is not simply an interaction length because fluctuations in shower development also contribute. The measurement at the Pierre Auger Observatory \cite{crossauger} uses showers in the energy interval $10^{18}$--$10^{18.5}$ eV. Telescope Array has applied a related approach at $10^{18.2}$--$10^{19}$ eV \cite{crossta}; a Glauber calculation connects the inferred proton--air cross section to the proton--proton cross section. The results are broadly compatible with extrapolations of the hadronic interaction models.

\begin{figure}[!htbp]
\centering\includegraphics[width=.45\linewidth]{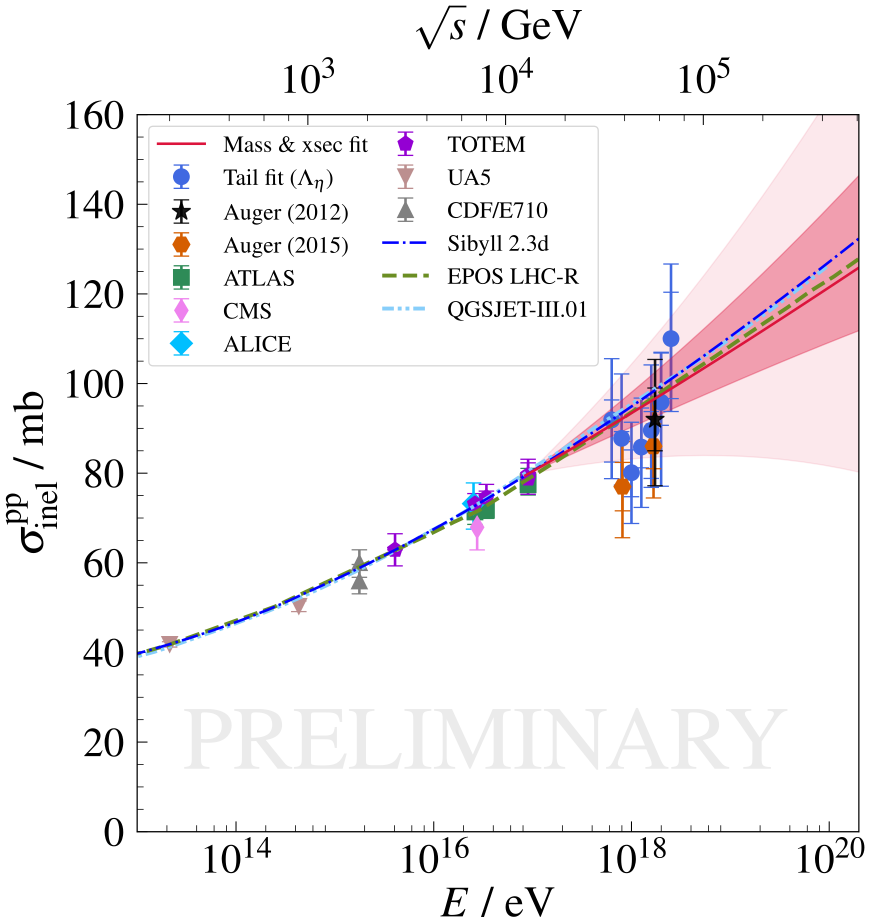}
\hfill
\centering\includegraphics[width=.45\linewidth]{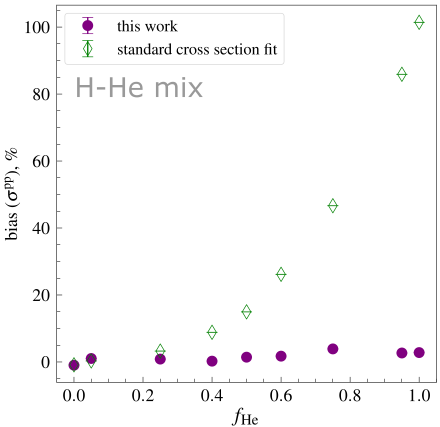}
\caption{Left: The energy evolution of proton--proton cross section obtained from various methods and experiments. Right: The bias on p-p cross-section as a function of helium fraction in the $\xm$ tail for the standard tail method and the novel method. Taken from Ref.~\cite{crossfit}.}
\label{fig:cross}
\end{figure}

A novel approach is to fit the complete $\xm$ distributions in several energy bins simultaneously, allowing both the primary fractions and the energy-dependent cross section to vary \cite{crossfit}. An additional shift of the simulated $\xm$ scale can be introduced. For Sibyll 2.3d \cite{sibyll}, a shift of approximately $10\pm2\,\mathrm{(stat.)}\pm14\,\mathrm{(syst.)}\,\unit$ towards deeper predictions is found. The resulting cross-section extrapolation remains compatible with the model predictions, see the left panel of Fig.~\ref{fig:cross}.

Two important systematic effects are the elasticity of hadronic interactions and the helium abundance. A modification of the elasticity can be compensated by a change in the cross section, leading to an anticorrelation of the fitted modifications. Furthermore, helium showers can populate the deep tail of the distribution and bias a cross-section estimate based on a proton-dominated sample. Fitting the complete distribution together with the primary fractions substantially reduces this latter bias in the tests shown in the right panel of Fig.~\ref{fig:cross}. 

\section{Joint constraints from longitudinal and lateral shower development}
Independent evidence for shortcomings in the simulations comes from the ground signal. Earlier hybrid analyses established a deficit in the simulated hadronic signal \cite{hadronic,muons}. In addition, the correlation between $\xm$ and the $S(1000)$, corrected for energy evolutions, $r_\text{G}(S_{38}^{*},\xm^{*})$, provides sensitivity to the mixing of primary masses with a comparatively weak dependence on the absolute scales of the two observables \cite{corr}. These observations motivate a simultaneous description of both observables in which the principal model discrepancies are treated as additional fit parameters.

The analysis of Ref.~\cite{hybrid} uses hybrid events in the energy interval $10^{18.5}$--$10^{19.0}$ eV. The observables are rescaled to a reference energy of $10^{18.7}$ eV, and two-dimensional distributions of $\xm$ and $S(1000)$ are fitted in five zenith-angle intervals simultaneously. The templates correspond to proton, helium, oxygen and iron primary particles. The ground signal is decomposed into an electromagnetic contribution and a hadronic contribution, the latter including the electromagnetic particles associated with the hadronic component. The approximate universality of the electromagnetic contribution \cite{Universality} motivates the following phenomenological modifications: $\xm\longrightarrow\xm+\dx,\; S_{\mathrm{had}}(\theta)\longrightarrow \rh(\theta)S_{\mathrm{had}}(\theta)$.
The parameters are assumed to be independent of primary mass and energy within the range of the fit. The zenith-angle dependence of $\rh$ is parametrized linearly in the atmospheric depth after shower maximum and specified by its values at representative angles of $\theta_\text{min}\approx28^\circ$ and $\theta_\text{max}\approx55^\circ$. A positive $\dx$ favours a heavier inferred mass composition at fixed measured $\xm$, thereby increasing the predicted hadronic signal and reducing the additional rescaling required to describe the ground data.

\begin{figure}[!htbp]
\centering\includegraphics[width=.45\linewidth]{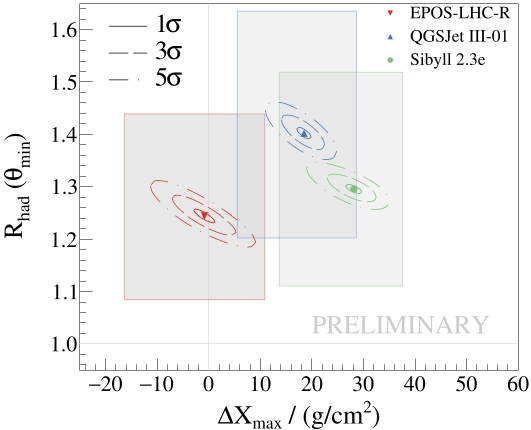}
\hfill
\centering\includegraphics[width=.45\linewidth]{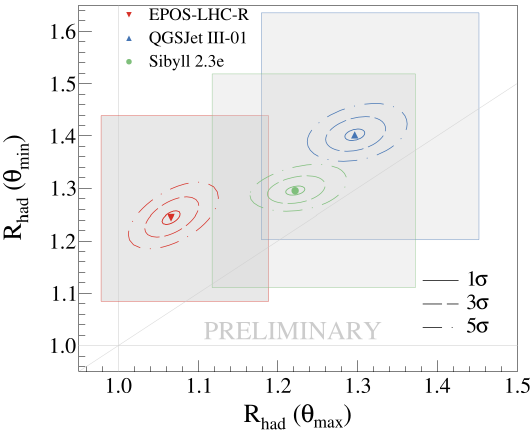}
\caption{Preliminary [$\xm$,$S(1000)$] fit results for the models EPOS-LHC-R, QGSJet III-01 and Sibyll 2.3e. Left: Correlation between the shift of the predicted $\xm$ scale and the hadronic rescaling at the smaller zenith angle. Right: Hadronic rescalings at the two representative zenith angles. The statistical uncertainties are shown in ellipses and the systematic ones in shaded bands. Taken from Ref.~\cite{newmodels}.}
\label{fig:hybridfit}
\end{figure}

For all three considered models, deeper simulated showers are preferred. The remaining hadronic-signal deficit is reduced to a required enhancement of approximately 15--25\%, and differences between the inferred primary fractions are diminished. The improvement in the data description remains above $5\sigma$ for the experimental systematic variations considered in that analysis. The modifications should not be interpreted as a unique microscopic correction to the interactions; they are an effective description of the principal discrepancies in the shower observables.

The analysis has been extended to the updated models EPOS-LHC-R \cite{eposlhcr}, QGSJet~III-01 \cite{qgsjetiii} and Sibyll 2.3e (very similar to Sibyll~2.3d). The results of Ref. \cite{newmodels} indicate that the absolute $\xm$ scale of EPOS-LHC-R is compatible with the hybrid data without a significant shift, see the left panel of Fig.~\ref{fig:hybridfit}. In contrast, the other two models still prefer positive shifts. The agreement in $\xm$ for EPOS-LHC-R does not imply agreement in all shower properties: the zenith-angle dependence of its fitted hadronic rescaling, see the right panel of Fig.~\ref{fig:hybridfit}, is the most pronounced among the updated models, indicating a discrepancy in the attenuation of the hadronic component.

No significant energy dependence of the fitted $\dx$ is observed in the preliminary extension; the small trend is compatible with an expected systematic effect of approximately $(4\pm1)\,\unit$ per decade in energy. Further tests do not reveal a mass dependence of the modification parameters. The primary fractions obtained after allowing the scale to vary are relatively stable across the old and updated sets of models, suggesting that a substantial part of their original disagreement can be absorbed in the $\xm$ scale modification.

The comparison with the measured correlation of $\xm$ and ground signal provides an independent test. Among the updated models and the mass compositions inferred from unmodified FD templates considered in Ref.~\cite{newcorr}, only EPOS-LHC-R, with its deeper $\xm$ predictions and correspondingly heavier composition, is compatible with the measured correlation. 

The $\xm$ fluctuations predicted for heavy nuclei also merit attention: the unusually small fluctuations in EPOS-LHC \cite{eposlhc} and QGSJet III-01 are associated with their treatment of nuclear fragmentation. Such differences must be considered when using shower fluctuations to constrain mass composition and are therefore omitted in the following.

\section{Constraining the $\mathbf{\xm}$ scale at the highest energies}
The application of a Deep Neural Network (DNN) to SD time traces extends the measurement of the mean and standard deviation of the $\xm$ distribution to the highest energies with substantial statistics \cite{dnn}. 
In the parametrization of Ref.~\cite{moments}, the interpreted moments of logarithmic mass are
\begin{equation}
 \langle\ln A\rangle=\frac{\langle\xm\rangle-\langle\xm\rangle_p}{f_E},\qquad
 \sigma^2(\ln A)=\frac{\sigma^2(\xm)-\sigma^2_{\mathrm{sh}}(\langle\ln A\rangle)}{b\sigma_p^2+f_E^2},
\end{equation}
where the coefficients and intrinsic shower fluctuations are model dependent. The second relation demonstrates why even the interpretation of the measured $\xm$ variance depends on the absolute $\xm$ scale through the inferred mean logarithmic mass ($\langle\ln A\rangle$). A negative inferred variance is unphysical (QGSJet models) and signals an underestimation in the predicted $\xm$ scale. Likewise, an evolving $\langle\ln A\rangle$ accompanied by a nearly vanishing variance over a broad energy interval is difficult to reconcile with a smooth transition between distinct nuclear species (Sibyll models).

Above about 40 EeV, the measured elongation rate is compatible with a constant mass composition. The small measured $\xm$ fluctuations strongly restrict the allowed compositions. The predictions of the models for the elongation rate and the $\xm$ fluctuations are comparatively similar, whereas their absolute $\xm$ scales differ considerably. This motivates using the measured $\xm$ fluctuations at the highest energies to delimit the range of plausible $\xm$ scale shifts.

\begin{figure}[!htbp]
\centering\includegraphics[height=.45\textheight]{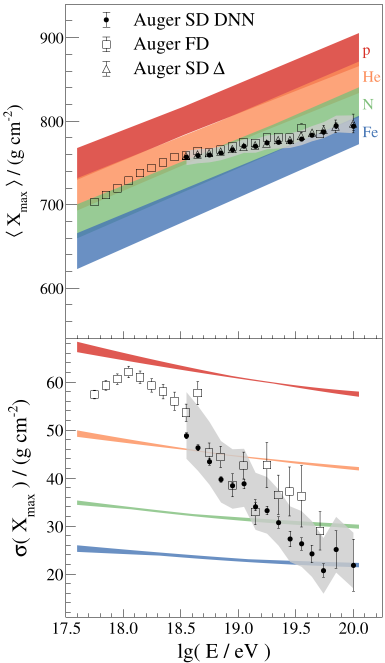}
\hfill
\centering\includegraphics[height=.45\textheight]{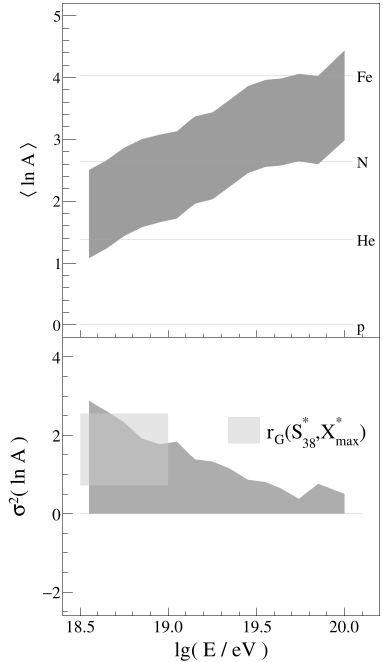}
\caption{Left: Preliminary combined constraints on the predicted $\xm$ scale and on the interpreted mean and variance of $\ln A$ from the Light- and Heavy-metal scenarios. Right: Corresponding $\ln A$ moments. The light-gray band corresponds to the estimate from $r_\text{G}$ correlation between $\xm$ and $S(1000)$ \cite{corr}. The other bands are scenario and model envelopes.}
\end{figure}

Within the assumed range of nuclei, nitrogen and iron are used as limiting single-species mass compositions above 40 EeV being compatible with measured $\xm$ fluctuations. The Heavy-metal scenario follows the approach of Ref.~\cite{heavy}, while the Light-metal scenario represents the lightest limiting case considered for measured $\xm$ fluctuations. A constant shift $\dx$ is fitted to the predicted mean $\xm$ in the flux suppression region for each model and each scenario. The resulting shifts are listed in Table~\ref{tab:shifts}, together with those obtained independently from the [$\xm$,$S(1000)$] fits at lower energies.

\begin{table}[!htbp]
\centering\small
\caption{Fitted $\dx$ in $\unit$ for the two limiting scenarios above $10^{19.6}$~eV and for the [$\xm$,$S(1000)$] fits at $10^{18.5}$--$10^{19.0}$ eV \cite{hybrid,newmodels}. Statistical and systematic uncertainties are given separately.}
\begin{tabular}{lccc}
~~~~~Model & Light-metal & Heavy-metal & [$\xm$,$S(1000)$]\\
\midrule
EPOS-LHC-R & $-17\pm1{}^{+12}_{-7}$ & $16\pm1{}^{+9}_{-8}$ & $-1\pm2{}^{+12}_{-16}$\\
QGSJet II-04 & $~~19\pm1{}^{+12}_{-7}$ & $52\pm1{}^{+9}_{-8}$ & $47\pm2{}^{+9}_{-11}$\\
Sibyll 2.3d & $~-5\pm1{}^{+11}_{-8}$ & $29\pm1{}^{+12}_{-7}$ & $29\pm2{}^{+10}_{-13}$\\
\end{tabular}
\label{tab:shifts}
\end{table}

The Light-metal scenario is compatible with the fluctuation measurement only near the edge of the systematic uncertainties. For the models considered, the combined scenarios delimit a relatively narrow range of absolute scales, around the level of the EPOS-LHC-R prediction within approximately $25\,\unit$ when allowing for systematic uncertainty of $\xm$ measurement, see Table~\ref{tab:shifts}. 

The independent shifts from [$\xm$,$S(1000)$] fits are compatible with the range delimited by the scenarios. 
It supports the interpretation that the absolute scale of the longitudinal development is an important source of the apparent model dependence of mass composition. It does not establish that nitrogen or iron is the actual composition above 40 EeV, nor does it exclude all possible alternatives involving changes to intrinsic shower fluctuations or a broader set of nuclei.

\subsection{Implications for primary fractions}
Using the shifted templates to fit the FD $\xm$ distributions from Ref.~\cite{fractions} yields two limiting energy evolutions of the mass composition, assuming the energy independent $\dx$. These preliminary fits employ proton, helium, nitrogen and iron nuclei templates, in contrast to the oxygen representative used in the [$\xm$,$S(1000)$] fits. 
The relatively similar results across the models after shifting their scales indicate that the dominant uncertainty in these fractions can be characterized by the allowed range of $\dx$ rather than by a discrete choice of hadronic interaction model alone.

\begin{figure}[!htbp]
\centering\includegraphics[width=.45\linewidth]{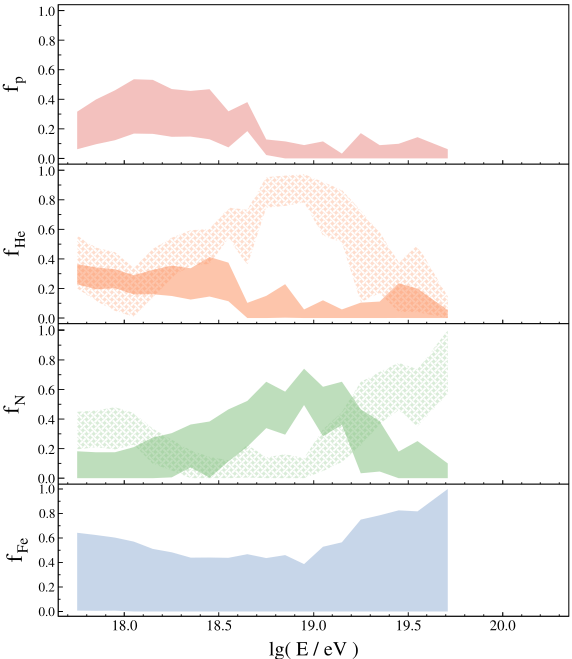}
\hfill
\centering\includegraphics[width=.49\linewidth]{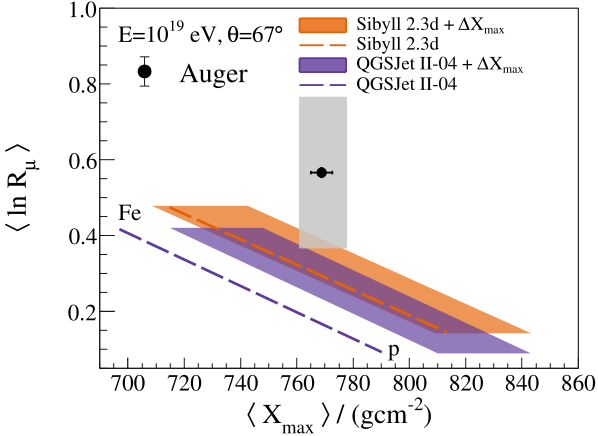}
\caption{Left: Preliminary ranges of primary fractions inferred from the limiting scenarios. The proton and iron bands delimit the approximate ranges under the scenario assumptions; the helium and nitrogen bands (light- and dark-shaded for Light- and Heavy-metal scenario, respectively) do not necessarily encompass all intermediate solutions. Right: Preliminary comparison of the muon measurements of inclined showers at the Pierre Auger Observatory \cite{muons} with model predictions and after the shifts of the $\xm$ scale.}
\label{fig:fractions}
\end{figure}

The dependence of the fitted proton and iron fractions on a continuous shift of the $\xm$ scale is approximately monotonic in the performed scans in $\dx$. The two limiting scenarios can therefore provide useful bounds for these extreme masses, see the left panel of Fig.~\ref{fig:fractions}. The behaviour of the intermediate components is not necessarily monotonic, and a scan of the allowed $\xm$ scale is required to determine the maximal ranges of helium and nitrogen fractions. 

\section{Implications for the muon deficit}
The shift of the $\xm$ scale also affects the comparison between observed and simulated muon signals. For inclined showers (zenith angle above 60$^\circ$), the electromagnetic component of the air-shower cascade is largely attenuated, making the ground signal particularly sensitive to muons. The measurements of the muon content by the Pierre Auger Observatory \cite{muons} can be compared with the original and shifted model predictions for the two limiting scenarios. 
The preliminary comparison for QGSJet II-04 and Sibyll 2.3d indicates a remaining required muon enhancement at the level of $\approx$20--40\%. This is compatible with the [$\xm$,$S(1000)$] results from \cite{hybrid} within the uncertainties.

\section{Conclusions}
Measurements of $\xm$ and ground signal provide complementary information on hadronic interactions and UHECR mass composition. The available cross-section measurements using $\xm$ distributions are broadly compatible with the cross-section extrapolations of current hadronic interaction models. The hybrid analyses nevertheless favour modifications of the predicted $\xm$ scale and hadronic signal on ground. Updated models improve some aspects of the description, with EPOS-LHC-R reproducing the absolute $\xm$ scale within the [$\xm$,$S(1000)$] fit uncertainties, but discrepancies in the hadronic signal persist.

The small fluctuations of $\xm$ measured above 40 EeV provide a powerful additional constraint. Under the assumptions of the Light- and Heavy-metal scenarios, the scale of the predicted $\xm$ can be restricted to a range around EPOS-LHC-R, approximately within $25\,\unit$. The preliminary scenario fits provide comparatively model-insensitive constraints on proton and iron primary fractions, while a more complete scan is needed for intermediate masses. These constraints also reduce the inferred muon deficit.

\section*{Acknowledgements}
The work was supported by the Czech Academy of Sciences: LQ100102401, Czech Science Foundation: 24-13049S, MEYS Czech Republic: FORTE CZ.02.01.01/00/22 008/0004632. The author is very grateful to the Pierre Auger Collaboration for discussions about this work.

\end{document}